\pdfoutput=1
\documentclass[aps,prl,reprint,twocolumn,floatfix,
superscriptaddress,longbibliography,nofootinbib]{revtex4-2}
\usepackage{tabularx}
\makeatletter
\def\hlinewd#1{\noalign{\ifnum0=`}\fi\hrule \@height #1
\futurelet\reserved@a\@xhline}
\makeatother
\usepackage{scrextend}

\usepackage{cellspace}
\usepackage{amsmath}
\usepackage{amssymb}
\usepackage{epsfig}
\usepackage{graphicx}
\usepackage{xcolor}
\usepackage{hyperref}
\usepackage{dcolumn}
\usepackage{slashed}
\usepackage{rotating}
\usepackage[utf8]{inputenc}
\usepackage[normalem]{ulem}
\usepackage{mathrsfs}

\usepackage[vcentermath]{youngtab}
\usepackage{ytableau}

\usepackage{calligra}

\newcommand{\SMlink}{\hyperref[S-sm]{Supplemental Material}}
\newcommand{\bdm}{\begin{displaymath}}
\newcommand{\edm}{\end{displaymath}}
\newcommand{\bea}{\begin{eqnarray}}
\newcommand{\eea}{\end{eqnarray}}

\definecolor{nicered}{rgb}{0.7,0.1,0.1}
\definecolor{nicegreen}{rgb}{0.1,0.5,0.1}
\hypersetup{colorlinks,citecolor=nicegreen,linkcolor=nicered,urlcolor=nicered}

\def\eq#1{{Eq.~(\ref{#1})}}

\def\fig#1{{Fig.~\ref{#1}}}

\def\Table#1{{Table~\ref{#1}}}

\def\gsim{\raise0.3ex\hbox{$\;>$\kern-0.75em\raise-1.1ex\hbox{$\sim\;$}}}
\def\lsim{\raise0.3ex\hbox{$\;<$\kern-0.75em\raise-1.1ex\hbox{$\sim\;$}}}

\def\mb[#1]{\mathbf{#1}}

\newcommand{\beq}{\begin{equation}}
\newcommand{\eeq}{\end{equation}}
\newcommand{\beqa}{\begin{eqnarray}}
\newcommand{\eeqa}{\end{eqnarray}}

\newcommand{\Sec}[1]{ \medskip \noindent {\sl \bfseries #1}}

\usepackage[T1]{fontenc}
\usepackage{amsmath,amssymb,bm,graphicx,booktabs,array,microtype}
\usepackage{newunicodechar}
\usepackage{needspace}
\DeclareUnicodeCharacter{2212}{\ensuremath{-}}
\DeclareUnicodeCharacter{2113}{\ensuremath{\ell}}

\newcommand{\dd}{\mathrm d}

\newcolumntype{L}[1]{>{\raggedright\arraybackslash}p{#1}}

\newcommand{\geff}{g_{\rm Na}}

\begin{document}
\title{First Ultra-low Background Search for \texorpdfstring{\textbf{\textsuperscript{23}Na}}{23Na} Axions from Carbon-Burning Stars \\ with SALE under Gran Sasso}
\newcommand{\padova}{Istituto Nazionale di Fisica Nucleare, Sezione di Padova, Via F.~Marzolo 8, 35131 Padova, Italy}
\newcommand{\lngs}{Istituto Nazionale di Fisica Nucleare, Laboratori Nazionali del Gran Sasso, 67100 Assergi (AQ), Italy}
\author{Carlo Broggini}
\email{carlo.broggini@pd.infn.it}
\affiliation{\small \it \padova}
\author{Giuseppe Di Carlo}
\email{giuseppe.dicarlo@lngs.infn.it}
\affiliation{\small \it \lngs}
\author{Luca Di Luzio}
\email{luca.diluzio@pd.infn.it}
\affiliation{\small \it \padova}
\author{Matthias Laubenstein}
\email{matthias.laubenstein@lngs.infn.it}
\affiliation{\small \it \lngs}
\author{Claudio Toni}
\email{claudio.toni@pd.infn.it}
\affiliation{\small \it \padova}

\begin{abstract}
Resonant absorption on sodium offers a way to search for axions emitted by
carbon-burning stars in the Milky Way. Originally proposed for NaI
dark-matter detectors, this process probes the nucleon couplings of the
QCD axion. 
We report a direct search for this Galactic axion line with SALE (Stellar Axion
Low-background Experiment) at the underground Gran Sasso National
Laboratories, using a passive 2-kg NaCl target for axion capture and a
separate germanium spectrometer to detect the de-excitation photons.
In 55.53 live days we find no evidence for the 440.2-keV de-excitation line and set a 90\% Bayesian credible
upper limit of 6.30 detected signal events.
Assuming the predicted Galactic flux of light axions and neglecting
attenuation in the Earth,
we exclude $2.20\times10^{-6}\lesssim|g_{app}-0.062g_{ann}|\lesssim1.27\times10^{-2}$, where $g_{app}$ and $g_{ann}$ are the proton and neutron couplings. These results place new direct constraints on a substantial region of the
strong-coupling Turner window, beyond the reach of conventional supernova
cooling bounds.
\end{abstract}
\maketitle

\Sec{Introduction.}
Why the strong interaction preserves the combined charge-conjugation and parity (CP) symmetry to such high accuracy remains an open question in particle physics. Quantum chromodynamics (QCD) permits a CP-violating interaction, but its contribution to the neutron electric dipole moment is constrained to be extremely small. The axion provides a dynamical explanation by relaxing the corresponding QCD parameter toward a CP-conserving value~\cite{Peccei:1977hh,Peccei:1977ur,Weinberg:1977ma,Wilczek:1977pj}. This mechanism necessarily induces interactions with nucleons. Although their individual strengths are model dependent, couplings to protons and neutrons are therefore an intrinsic part of QCD axion phenomenology (see e.g.~\cite{DiLuzio:2020wdo,Irastorza:2018dyq}).

Stars provide both a means of constraining these interactions and a source of axions for direct searches. Axions produced in a stellar interior can carry energy away, affecting how the star cools~\cite{Caputo:2024oqc,Carenza:2024ehj}. This argument changes when the interactions become strong enough that axions are reabsorbed before escaping. In particular, axion trapping in a supernova core alters the usual cooling bound~\cite{Burrows:1990pk}, motivating direct tests of the strong-coupling regime historically associated with the Turner window~\cite{Turner:1989vc}. Searching for stellar axions tests this regime without requiring them to make up the dark matter.

A particularly useful source is the 440.2-keV transition in $^{23}$Na from its
first excited state ($J^\pi=5/2^+$) to its ground state
($J^\pi=3/2^+$)~\cite{ShamsuzzohaBasunia:2021nun}.
During carbon burning, 
massive stars synthesize sodium through the process ${}^{12}\mathrm{C} + {}^{12}\mathrm{C} \to {}^{23}\mathrm{Na} + p$ 
at temperatures of order $10^9~{\rm K}$, thermally populating its 440.2-keV excited state. This state can release its energy by emitting an axion instead of a photon, converting stellar heat into axion emission~\cite{Haxton:1991pu}. The Galactic population of carbon-burning stars therefore supplies a persistent, narrow axion line~\cite{Haxton:2025xqz}. Carbon-burning stars can remain transparent to axions over a range of couplings for which the hotter, denser cores of supernovae already trap them~\cite{Burrows:1990pk}. An axion arriving at Earth can excite the same transition in a sodium target, whose subsequent de-excitation produces a detectable photon. For solar axions, resonant absorption was proposed for the 14.4-keV line in $^{57}$Fe~\cite{Moriyama:1995bz} and used in a search for the 478-keV line in $^{7}$Li~\cite{Krcmar:2001si}. Haxton \textit{et al.} proposed using existing NaI dark-matter arrays as both absorbers and photon detectors for this process~\cite{Haxton:2026ura,Haxton:2026pty},
\begin{equation}
 a+{}^{23}{\rm Na}\longrightarrow{}^{23}{\rm Na}^{*} (440.2 \ \text{keV})
   \longrightarrow{}^{23}{\rm Na}+\gamma .
 \label{eq:process}
\end{equation}
Natural sodium consists essentially of $^{23}$Na, so no isotopic enrichment is required.
The source and absorber select the same nuclear transition. For the dimensionless pseudoscalar axion couplings $g_{app}$ and $g_{ann}$ to protons and neutrons, the shell-model matrix elements of Ref.~\cite{Haxton:1991pu} give the effective sodium coupling~\cite{Haxton:2026ura,Haxton:2026pty}
\begin{equation}
 |\geff|\simeq |g_{app}-0.062\,g_{ann}|.
 \label{eq:coupling}
\end{equation}
Sodium is thus primarily a probe of the proton coupling, except when the neutron contribution is enhanced or the two terms cancel.

Here we report the first ultra-low background (ULB) search for the Galactic sodium axion line by resonant capture. SALE (Stellar Axion Low-background Experiment) is installed at the underground Gran Sasso National Laboratories (LNGS). We follow a different experimental path from active NaI arrays: a passive sodium-bearing target supplies the absorber, while a separate germanium spectrometer detects the photon.
In a joint fit to the spectra recorded with and without the salt target,
we find no evidence for an axion-induced line at 440.2~keV. We therefore
set an upper limit on the rate of axion captures followed by photon
emission. We use the predicted Galactic axion flux and the sodium absorption
cross section to translate the rate limit into a bound on axion--nucleon
couplings. The resulting exclusion covers part of the Turner window not
constrained by conventional SN1987A cooling
bounds~\cite{Raffelt:1987yt,Carenza:2019pxu} and complements the
solar-axion limit derived from Sudbury Neutrino Observatory
data~\cite{Bhusal:2020bvx}.

\begin{figure}[tb]
 \centering
 \includegraphics[width=\columnwidth]{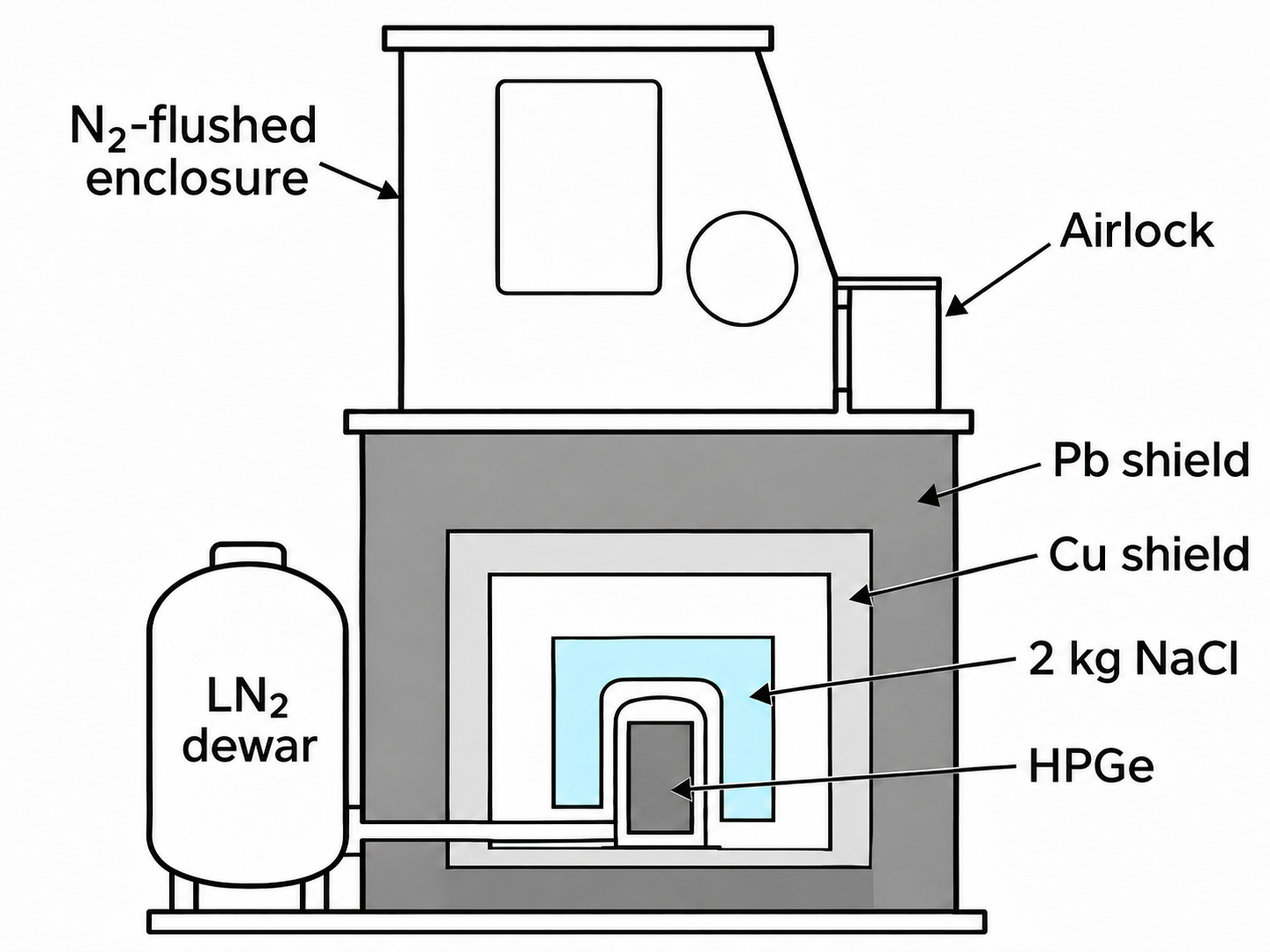}
 \caption{\label{fig:detector}Simplified vertical section of the GeMPI-based SALE concept. The passive NaCl target (blue) surrounds the endcap of the high-purity germanium (HPGe) detector in a Marinelli-type geometry inside copper and lead shielding. A nitrogen-flushed handling enclosure and airlock protect against radon ingress; an external liquid-nitrogen ($\mathrm{LN}_2$) dewar cools the crystal. The core layout is simplified from Refs.~\cite{Neder2000GeMPI,Heusser2006GeMPI}; dimensions and target placement are schematic, not an as-built drawing of GeMPI4.}
\end{figure}

\Sec{Detector and data set.}
We place 2~kg of 99.999\%-pure NaCl (less than 3~ppm of natural
potassium by mass) in a cylindrical plastic container surrounding the endcap of GeMPI4, a high-purity germanium spectrometer, in a Marinelli-type geometry~\cite{Hill1950Marinelli}. This arrangement increases the solid angle subtended by the detector at the target, favoring collection of the de-excitation photons~\cite{Heusser2006GeMPI}. \fig{fig:detector} illustrates the detection concept and the main elements of the GeMPI design~\cite{Neder2000GeMPI,Heusser2006GeMPI}. 
The rock overburden reduces the cosmic-muon flux by approximately six orders
of magnitude and the neutron flux by three orders of magnitude.
Moreover, the detector setup is placed in the Subterranean Low Level Assay
(STELLA) laboratory at LNGS~\cite{Laubenstein2017STELLA}. A combined shield
against neutrons (of water/polyethylene) and gamma rays (steel)
encloses the room housing the most sensitive ULB high-purity
germanium detectors. The additional neutron shielding is estimated to reduce
the underground neutron flux by another order of magnitude, further suppressing
the neutron-induced background.
Selected radiopure cryostat materials and copper--lead shielding suppress
radioactive backgrounds,
while a nitrogen-flushed enclosure and an airlock limit radon ingress,
including during sample changes.

Published GeMPI measurements demonstrate the exceptional sensitivity enabled by this design~\cite{Cerroni:2023qoo,Broerman:2022tcy}.
The original spectrometer achieved an integral background of about $0.15~{\rm counts/min}$ over 50--2750~keV, with most background-line rates below one count per day~\cite{Neder2000GeMPI}. Subsequent large-sample measurements reached material-screening sensitivities of order $10~\mu{\rm Bq/kg}$ for selected radionuclides~\cite{Heusser2006GeMPI}. This combination of ULB operation and high-resolution gamma spectroscopy is central to SALE's search for a weak 440.2-keV line. For the present measurement, the background is determined directly from the SALE spectra rather than from these historical performance benchmarks. Separating the target from the spectrometer allows a target-out measurement with the same crystal.

For 440.2-keV photons emitted in the salt, the simulated absolute
full-energy peak efficiency is $\epsilon_\gamma = 0.024 \pm 0.002$
(Sec.~\ref{sec:sm-detector} of the \SMlink). We use the nominal
efficiency to infer the capture-rate limit and assess the effect of
its uncertainty in Sec.~\ref{sec:sm-rate}.

\begin{figure}[t]
 \centering
 \includegraphics[width=\columnwidth]{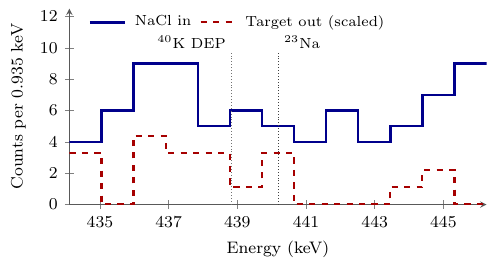}
 \caption{\label{fig:spectrum}GeMPI4 spectra near the 440.2-keV sodium transition. Each displayed bin groups five native channels. The target-out counts are multiplied by $55.533/50.556$ for display only. Vertical markers indicate the possible $^{40}$K double-escape peak (DEP) and the axion signal. The fit uses unsubtracted integer counts in both spectra.}
\end{figure}

The target-in measurement campaign ran from October 1 to December 4, 2026.
The two runs give 55.533~live days; the target-out spectrum gives 50.556~live days. The nominal fit window includes all native channels with central energies within 6~keV of 440.2~keV. There are 79 events with the target and 20 without it in this interval. The average target-out rate in the window is $0.0326~{\rm counts/(day\,keV)}$. \fig{fig:spectrum} shows both spectra normalized to the target-in live time. Their difference across the full interval is not a line yield: inserting the salt can introduce both a continuum and a nearby background peak.

\Sec{Search for the sodium line.}
We search for a line at 440.2~keV in the target-in spectrum, using the
target-out spectrum to constrain the background. A nearby 
peak can arise from the 1460.822-keV photon emitted by $^{40}$K. If this
photon produces an electron--positron pair in germanium and both
annihilation photons escape, only 438.824~keV is deposited. The
resulting double-escape peak lies just 1.376~keV below the signal,
less than the adopted detector resolution of 2.0~keV full width at
half maximum (FWHM).\footnote{The adopted resolution is a conservative
estimate. A fit to the 351.9-keV $^{214}$Pb line in the combined
target-in spectrum gives a FWHM of about 1.6~keV.} We therefore include both peak contributions
in the joint spectral fit.

The joint likelihood is a product of independent Poisson terms, one
for each channel in each GeMPI4 spectrum. Both peaks are modeled as
Gaussians integrated over the channel boundaries. The smooth continuum,
which can include counts from Compton scattering, is taken to be
constant across the analysis window. It consists of a common ambient
rate and an additional nonnegative contribution associated with the
salt in the target-in spectrum. We assign uniform priors to the
nonnegative component strengths and marginalize over the background
rates to obtain the signal posterior. The peak templates and statistical
model are detailed in Secs.~\ref{sec:sm-response}
and~\ref{sec:sm-likelihood}.

The joint likelihood is maximized at zero signal yield. We therefore
obtain the following one-sided 90\% credible upper limit on the expected
total number $S$ of detected events in the signal peak:
\begin{equation}
 S_{90}=6.30\ \text{events}.
 \label{eq:s90}
\end{equation}
Varying the width of the fit window and repeating the fit with and without the double-escape component gives limits of 5.68--8.57 events, shifting the lower coupling boundary by at most about 8\% (Sec.~\ref{sec:sm-stability}).

\Sec{From line counts to axion couplings.}
To compare with the reference calculation for 500~kg~yr of NaI~\cite{Haxton:2026ura,Haxton:2026pty}, we express our exposure in terms of the same number of $^{23}$Na nuclei. The 2-kg NaCl target contains as much sodium as $M_{\rm eq}=5.13~{\rm kg}$ of NaI, giving $M_{\rm eq}t=0.7799~{\rm kg\,yr}$. Let $R_{440}$ be the rate of axion captures followed by emission of a 440.2-keV photon per unit NaI-equivalent mass. The expected number of detected signal events is then $S=\epsilon_\gamma M_{\rm eq}t R_{440}$. Substituting $S_{90}=6.30$ events and $\epsilon_\gamma M_{\rm eq}t=0.01872~{\rm kg\,yr}$ gives the 90\% upper limit on this rate,
\begin{equation}
 R_{440}^{90}=\frac{S_{90}}{\epsilon_\gamma M_{\rm eq}t}
     =3.37\times10^2~({\rm kg\,yr})^{-1}.
 \label{eq:rate}
\end{equation}
The experimental rate limit in \eq{eq:rate} depends on the count limit, the exposure, and the nominal photopeak efficiency, but not on the predicted Galactic axion flux. The coupling enters through the predicted rate $R_{440}^{\rm pred}(\geff)$. We exclude values of $\geff$ for which this prediction exceeds $R_{440}^{90}$.

The predicted rate is obtained from the Galactic axion flux and the line-averaged sodium absorption cross section, accounting for the number of $^{23}$Na nuclei per kilogram of NaI and the photon-emission branching fraction [\eq{eq:rate_factors}]. The Galactic flux calculation combines models of axion emission from individual carbon-burning stars with simulations of their populations in the Milky Way~\cite{Haxton:2025xqz,Haxton:2026pty}. We use the median of the resulting flux distribution.

When stellar reabsorption is negligible, both the flux and the absorption cross section scale as $|\geff|^2$. For light axions, the resulting rate is
\begin{equation}
 R_{440}^{\rm pred}(\geff)\simeq R_0
    \left(\frac{|\geff|}{10^{-7}}\right)^4,
\end{equation}
where $R_0=1.44\times10^{-3}~({\rm kg\,yr})^{-1}$ follows from the median flux and line-averaged cross section (Ref.~\cite{Haxton:2026pty}; Sec.~\ref{sec:sm-rate}). Equating the prediction to the rate limit in \eq{eq:rate} gives the lower exclusion boundary,
$|\geff|_{\rm low}\simeq 10^{-7}(R_{440}^{90}/R_0)^{1/4}\simeq 2.20\times10^{-6}$.

\begin{figure*}[t]
\centering
\includegraphics[width=\textwidth]{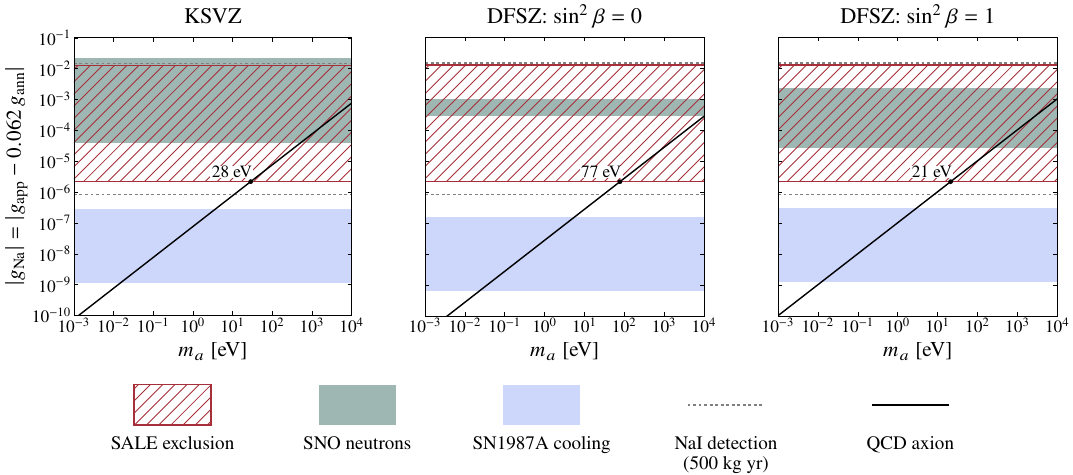}
\caption{\label{fig:parameter_space}SALE and astrophysical constraints on the effective sodium coupling $|\geff|$ versus axion mass for the KSVZ and DFSZ nucleon-coupling benchmarks. Red hatching denotes the SALE exclusion from \eq{eq:interval};
blue shading denotes the reference SN1987A cooling
band~\cite{Raffelt:1987yt,Carenza:2019pxu}, and teal shading denotes
the SNO solar-axion bound~\cite{Bhusal:2020bvx}. Statistical and systematic uncertainties on the SALE boundaries are not visible on this scale (Secs.~\ref{sec:sm-likelihood}--\ref{sec:sm-rate}); see Sec.~\ref{sec:sm-coupling} for comparison bounds. Dashed boundaries show the projected $3\sigma$ NaI sensitivity for 500~kg~yr with COSINE-100 background and resolution~\cite{Haxton:2026ura,Haxton:2026pty}, reaching down to $|\geff|\simeq8.4\times10^{-7}$. Black lines are QCD-axion trajectories; points mark the lower SALE intersections.}
\end{figure*}

At larger couplings, reabsorption in the carbon-burning stars themselves suppresses the escaping flux, giving rise to the upper boundary of the SALE exclusion. To obtain both boundaries, we use the full light-axion count curve, including stellar opacity, rescaled to the SALE exposure and photopeak efficiency (Refs.~\cite{Haxton:2026ura,Haxton:2026pty}; Sec.~\ref{sec:sm-rate}). The predicted yield exceeds $S_{90}$ for approximately
\begin{equation}
 2.20\times10^{-6}\ \lesssim\ |\geff|\ \lesssim\ 1.27\times10^{-2}.
 \label{eq:interval}
\end{equation}
The endpoints are read from the stellar-opacity calculation, not from a posterior with a uniform prior on the coupling. This interpretation assumes $m_a\ll440.2~{\rm keV}$ and neglects attenuation inside the Earth. The latter is negligible at the lower crossing but can matter for trajectories through the Earth near the upper crossing, as discussed in Sec.~\ref{sec:sm-propagation}. Preferential attenuation of axions arriving through the Earth, compared with those from above, could then modulate the line rate over a sidereal day as the anisotropic Galactic source distribution moves across the local sky. Following a detection, this time dependence could help test the signal's Galactic origin without event-by-event directional reconstruction.

If the nearby red supergiant Betelgeuse were in late carbon burning, it could raise the 440.2-keV axion flux at Earth by nearly an order of magnitude~\cite{Haxton:2026pty}. We do not include this enhancement in the exclusion limits because the star's evolutionary stage is uncertain~\cite{Molnar2023Betelgeuse}.

\Sec{Implications for axion parameter space.}
The exclusion in \eq{eq:interval} constrains a combination of proton and neutron couplings, not either coupling independently. Following the comparison in Refs.~\cite{Haxton:2026ura,Haxton:2026pty}, \fig{fig:parameter_space} fixes their ratio to KSVZ~\cite{Kim:1979if,Shifman:1979if} and DFSZ~\cite{Zhitnitsky:1980tq,Dine:1981rt} benchmarks.
Sensitivity is lost along the cancellation direction $g_{app}=0.062g_{ann}$.

The black trajectories impose the QCD-axion relation between mass and couplings. Their intersections with the lower SALE boundary give $m_a\simeq28~{\rm eV}$ for KSVZ and approximately 21--77~eV for the two DFSZ benchmarks. The shaded SALE band is a coupling exclusion in the light-axion limit; these intersections indicate the lower mass reach for each benchmark (Sec.~\ref{sec:sm-rate}).

For KSVZ-like hadronic couplings, the SNO exclusion~\cite{Bhusal:2020bvx} begins at $|\geff|\simeq4.0\times10^{-5}$, about 18 times the SALE threshold. The additional reach below SNO lies above the reference SN1987A cooling band in \fig{fig:parameter_space}. Section~\ref{sec:sm-coupling} details the stellar assumptions behind this comparison, while Sec.~\ref{sec:sm-models} discusses its implications for specific QCD axion models in light of bounds on axion couplings to photons and electrons and the assumed cosmological history.

\Sec{Outlook.}
We set a direct limit on the resonant capture of Galactic axions from carbon-burning stars in the first search to combine a passive salt target with ULB germanium spectroscopy. We acquired dedicated target-in data rather than reusing NaI spectra from direct dark-matter searches. The rate bound in \eq{eq:rate} can be applied to revised stellar-flux or propagation calculations without refitting the photon spectra.

For unchanged detector response and stable, statistically limited backgrounds, the lower coupling reach of SALE scales approximately as $t^{-1/8}$. An exposure-only extrapolation of the present bound to one live year gives an indicative lower reach of $|\geff|\simeq1.7\times10^{-6}$.

Dedicated searches for the 440.2-keV line in NaI spectra from DAMA/LIBRA~\cite{DAMA:2008bis}, ANAIS-112~\cite{Coarasa:2024xec}, COSINE-100~\cite{COSINE-100:2024ola}, COSINE-100U~\cite{Lee:2026juj}, and SABRE North and South~\cite{Cataldi:2024vmu,SABRESouth:2024bpv} could extend the reach to smaller axion--nucleon couplings. The dashed curves in \fig{fig:parameter_space} show the projected $3\sigma$ sensitivity for a benchmark NaI exposure of 500~kg~yr, assuming the COSINE-100 background and energy resolution~\cite{Haxton:2026ura,Haxton:2026pty}. Such searches require a calibrated 
readout at the line energy and an assessment of signal acceptance and background for each experiment. With SALE, the axion line predicted from
carbon-burning stars already provides a new direct laboratory test of a substantial part
of the Turner window not covered by conventional supernova cooling
bounds.

\Sec{Note added.}
As we were finalizing this Letter, NEON reported an independent search
for the same line with NaI(Tl) crystals~\cite{NEON2026SodiumLetter,NEON2026SodiumAnalysis}.
The two searches set very similar limits on the resonant
capture rate and exclude nearly the same range of effective sodium couplings.

\begin{acknowledgments}
\Sec{Acknowledgments.}
We thank the director and staff of the Laboratori
Nazionali del Gran Sasso for their support. 
L.D.L. and C.T. are supported by the Italian Ministry of University and Research (MUR) through the FIS2 Consolidator Grant FIS-2023-02106, QAXION (CUP I53C25001880001). 
We acknowledge
the use of ChatGPT (OpenAI) for cross-checking the
data analysis;
the authors take full responsibility for the results and
conclusions.

\end{acknowledgments}
\bibliographystyle{apsrev4-1}
\let\SALEbibfont\bibfont
\renewcommand{\bibfont}{\SALEbibfont\linespread{0.96}\selectfont}
\bibliography{SALE_refs}
\let\bibfont\SALEbibfont
\onecolumngrid
\clearpage
\twocolumngrid
\appendix
\renewcommand{\appendixname}{}
\setcounter{section}{0}\setcounter{subsection}{0}
\setcounter{equation}{0}\setcounter{table}{0}\setcounter{figure}{0}
\counterwithout{equation}{section}
\renewcommand{\thesection}{S\arabic{section}}
\renewcommand{\theequation}{S\arabic{equation}}
\renewcommand{\thetable}{S\arabic{table}}
\renewcommand{\thefigure}{S\arabic{figure}}
\renewcommand{\theHequation}{S\arabic{equation}}
\renewcommand{\theHtable}{S\arabic{table}}
\renewcommand{\theHfigure}{S\arabic{figure}}
\begin{widetext}
\phantomsection\label{S-sm}
\pdfbookmark[0]{Supplemental Material}{sale-supplement}
\begin{center}
{\large\bfseries Supplemental Material for\\[2pt]
``First Ultra-low Background Search for \textbf{\textsuperscript{23}Na} Axions from Carbon-Burning Stars\\
with SALE under Gran Sasso''}\\[6pt]
Carlo Broggini, Giuseppe Di Carlo, Luca Di Luzio, Matthias Laubenstein, and Claudio Toni
\end{center}
\vspace{4pt}
This Supplemental Material describes the apparatus and exposure,
the measured spectra and detector response, the statistical analysis and
its stability under changes in the fit configuration, and the interpretation
of the line-count limit in terms of axion--nucleon couplings.
\begingroup
\let\SMcontentsline\contentsline
\def\contentsline#1#2#3#4{}
\def\SMtocstart{\let\contentsline\SMcontentsline}
\tableofcontents
\endgroup
\addtocontents{toc}{\protect\SMtocstart}
\end{widetext}

\Needspace{10\baselineskip}
\section{Target, detector, and exposure}
\label{sec:sm-detector}
SALE measures the photon emitted after resonant excitation of $^{23}$Na in a passive target. The 2-kg NaCl sample, of nominal 99.999\% purity, is held in a cylindrical plastic container surrounding the GeMPI4 endcap in a Marinelli-type geometry~\cite{Hill1950Marinelli}. By placing sample material around the endcap rather than only above it, this geometry increases the photon-collection solid angle~\cite{Heusser2006GeMPI}. GeMPI4 has an active germanium mass of 2.2~kg and a relative efficiency of 102\%: at a source distance of 25~cm, its 1332-keV photopeak efficiency is 1.02 times that of a standard $3\times3$-inch NaI(Tl) detector.
For 440.2-keV photons emitted in the salt, the simulated absolute
full-energy peak efficiency is $\epsilon_\gamma = 0.024\pm 0.002$, averaged
over emission positions and directions. The simulation accounts for
photon attenuation in the salt and its container, as well as the
response of GeMPI4 in the SALE geometry. We use
GESPECOR~\cite{Sima2001GESPECOR,Gurau2024GESPECOR}, a Monte Carlo code
that calculates detection efficiencies and accounts for source-matrix
effects and coincidence summing in gamma-ray spectrometry. The code
supports coaxial and well-type HPGe detectors and several source
geometries, including the Marinelli geometry used here.

The original GeMPI design was developed for material screening at Gran Sasso, at a depth of about 3800 metres water equivalent~\cite{Neder2000GeMPI,Heusser2006GeMPI}. Radiopure materials in the cryostat and its immediate surroundings suppress instrumental backgrounds. Copper and lead shield the counting chamber from external photons; a sealed enclosure maintained at slight positive nitrogen pressure and an airlock limit ingress of radon-bearing laboratory air. The SALE rate is normalized using the target-specific simulated efficiency and measured exposure, independently of the historical GeMPI screening benchmarks.

The two NaCl runs listed in \Table{tab:live} were acquired in the same target configuration and are combined channel by channel, giving a total live time of 55.533~days. The target-in measurement campaign ran from October 1, 2026 to December 4, 2026. The total counting rates within the analysis window are consistent between the two runs. The spectrum acquired with the NaCl target removed provides the background reference for the joint fit.
\begin{table*}[t]
\caption{\label{tab:live}GeMPI4 live times and event counts for the target-in and target-out spectra. Window counts refer to the nominal analysis window, comprising all complete native channels with central energies $E$ satisfying $|E-440.2~{\rm keV}|\leq6~{\rm keV}$. The combined NaCl exposure is the sum of the two individual runs.}
\begin{ruledtabular}
\begin{tabular}{lrrr}
Configuration & Live seconds & Live days & Window counts\\
\hline
NaCl, run 1 & $1\,156\,134$ & 13.38118 & 21\\
NaCl, run 2 & $3\,641\,937$ & 42.15205 & 58\\
NaCl, combined & $4\,798\,071$ & 55.53323 & 79\\
Target out & $4\,368\,033$ & 50.55594 & 20\\
\end{tabular}
\end{ruledtabular}
\end{table*}

\section{Energy channels and peak response}
\label{sec:sm-response}
The energy calibration is $E(C)=(0.03438+0.1869\,C)~{\rm keV}$,
where $C$ is the integer channel index. For a fit bin $j$ with channel
index $C_j$, the edges are $E_j^\pm=E(C_j\pm1/2)$ and the width is
$w_j=E_j^+-E_j^-=0.1869~{\rm keV}$. The nominal window includes all
channels whose centers lie within 6~keV of 440.2~keV. This selects
65 bins ($C_j=2323,\ldots,2387$), with outer edges at 434.110 and
446.258~keV. The 11 bins centered within 1~keV of the signal energy
contain eleven target-in and three target-out events. To infer the signal
yield, we fit the raw counts in all 65 bins of both spectra, including
empty bins, without rebinning, live-time scaling, or background
subtraction. The fit accounts for the additional continuum associated
with the salt and the neighboring double-escape peak.

\begin{figure*}[tp]
\centering
\includegraphics[width=\textwidth,height=0.74\textheight,keepaspectratio]{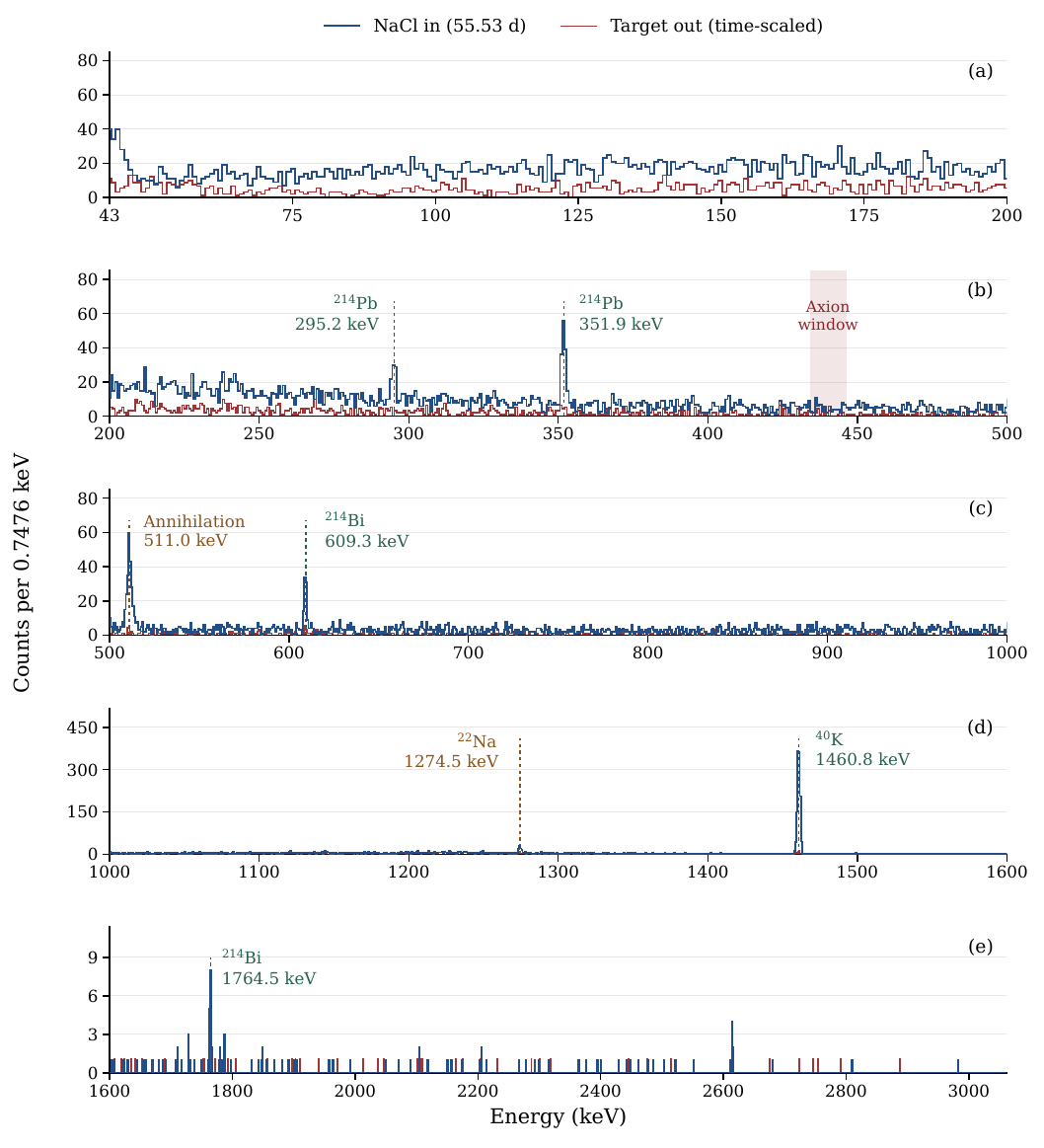}
\caption{\label{fig:full_spectrum}Full recorded energy range of the combined SALE spectrum and the GeMPI4 target-out reference, scaled to the SALE live time. For display only, counts in four adjacent channels are summed into bins of width 0.7476~keV. The panels have independent vertical scales. Green markers indicate $^{214}$Pb at 295.2 and 351.9~keV, $^{214}$Bi at 609.3 and 1764.5~keV, and $^{40}$K at 1460.8~keV. The $^{22}$Na line at 1274.5~keV and the 511-keV annihilation feature, which is not isotope specific, are labeled separately. The red band marks the nominal axion analysis window. No background subtraction is applied.}
\end{figure*}

The full-range spectra are shown in \fig{fig:full_spectrum}. In the combined target-in spectrum, the centroids of the $^{214}$Pb, $^{214}$Bi, and $^{40}$K lines agree with their assigned energies to within 0.3~keV under the adopted calibration. The 1274.5-keV line is attributed to $^{22}$Na (cosmogenic origins), which also contributes to the 511-keV annihilation feature. These identifications do not determine the spatial distribution of the contaminants or establish secular equilibrium within the decay chains.

The peak response is modeled by a Gaussian with a fixed FWHM of 2.0~keV, corresponding to a standard deviation $\sigma=0.8493~{\rm keV}$. The response to a line centered at $\mu$, integrated over channel $j$, is
\begin{equation}
 h_j(\mu)=\Phi\left(\frac{E_j^{+}-\mu}{\sigma}\right)
                 -\Phi\left(\frac{E_j^{-}-\mu}{\sigma}\right),
 \label{eq:template}
\end{equation}
where $\Phi$ is the standard-normal cumulative distribution. The signal and double-escape templates are $s_j=h_j(440.2~{\rm keV})$ and $d_j=h_j(438.824~{\rm keV})$, respectively. The signal energy is the evaluated $^{23}$Na transition energy~\cite{ShamsuzzohaBasunia:2021nun}; the double-escape energy is obtained by subtracting $2m_e$ from the evaluated $^{40}$K photon energy of $1460.822~{\rm keV}$~\cite{IAEA:2007DecayData}. The templates retain their full-peak normalization rather than being renormalized within the fit window.

\section{Joint spectral likelihood}
\label{sec:sm-likelihood}
The GeMPI4 target-in and target-out live times are denoted by $t_{\rm in}$ and $t_{\rm out}$, in days. The signal amplitude $S$ is the expected total number of detected signal events over the full peak. The total double-escape peak rate in the target-in configuration is $D$ (counts/day). The continuum comprises an ambient contribution $A$ and an additional contribution $U$ associated with the salt. Both are nonnegative rates per unit energy (counts/day/keV), taken to be constant across the fit window. To obtain the continuum rate in channel $j$, we multiply the rate per unit energy by the channel width $w_j$. The expected channel counts are
\begin{align}
 \lambda_{{\rm in},j}&{}=S s_j+t_{\rm in}[D d_j+(A+U)w_j],\nonumber\\
 \lambda_{{\rm out},j}&{}=t_{\rm out}[\alpha_{\rm out}D d_j+A w_j],
 \label{eq:primary}
\end{align}
where $\alpha_{\rm out}=0.02349$ is the measured ratio of the target-out to target-in $^{40}$K parent photopeak rates. The double-escape contribution is scaled by this factor under the assumption of a common escape-to-parent ratio in the two configurations, while the continuum is constrained independently. Parent photopeak rates are obtained from channels centered within 5~keV of 1460.822~keV, with the continuum estimated from sidebands 8--16~keV on either side of the line. After continuum subtraction and live-time normalization, the parent photopeak rates are 21.18 and 0.4975 counts/day with and without the NaCl target, respectively.

\Needspace{8\baselineskip}
For statistically independent spectra $s$, the likelihood, marginalized signal posterior, and one-sided 90\% credible upper limit are
\begin{align}
 {\cal L}(S,\boldsymbol\eta)&=\prod_s\prod_{j\in s}
       {\rm Pois}(n_{sj}\mid\lambda_{sj}),\nonumber\\
 p(S\mid n)&\propto {\bf1}_{S\geq0}
        \int_{\boldsymbol\eta\geq0}{\cal L}(S,\boldsymbol\eta)\,\dd\boldsymbol\eta,\nonumber\\
 \int_0^{S_{90}}p(S\mid n)\,\dd S&=0.90 .
 \label{eq:posterior}
\end{align}
In the nominal fit, the background parameters are $\boldsymbol\eta=(D,A,U)$. We take the prior to be constant over nonnegative values of $S$, $D$, $A$, and $U$, and zero elsewhere. The joint likelihood is maximized at $\widehat S=\widehat D=0$. The limit on $S$ is obtained from the normalized marginal posterior in \eq{eq:posterior}, integrating over the three background rates rather than fixing them at their best-fit values. 
By numerical integration, we obtain the 90th percentile of the signal posterior, $S_{90}=6.30$ events.

Fast neutrons can excite the same $^{23}$Na level by inelastic
scattering and produce photons at the signal energy~\cite{Mauerhofer2025NeutronGammas}.
The underground site and STELLA shielding strongly suppress the incident
neutron flux.

\section{Stability under fit-window and background variations}
\label{sec:sm-stability}
The stability of the inferred signal limit is assessed using fit-window half-widths $W=3$, 6, and 10~keV about 440.2~keV. Channels are selected by $|E(C)-440.2~{\rm keV}|\leq W$, and the peak templates are integrated over complete bins. The selected channel ranges are 2340--2371, 2323--2387, and 2302--2408, containing 35, 79, and 141 target-in events and 8, 20, and 33 target-out events, respectively.

At each window width we compare the nominal four-parameter model with a three-parameter fit in which the double-escape component is omitted by setting $D=0$ in \eq{eq:primary}. Both fits use the priors specified with \eq{eq:posterior} and the same energy calibration and peak width. The photopeak-rate ratio $\alpha_{\rm out}$ is fixed in the fits that include the double-escape component.

\Needspace{14\baselineskip}
\begin{table}[!htbp]
\caption{\label{tab:stability}One-sided 90\% credible upper limits on the total signal yield, in events, for fit-window half-width $W$, with and without the double-escape component. The nominal result is shown in bold.}
\begin{ruledtabular}
\begin{tabular}{ccc}
$W$ (keV) & $D=0$ (3 parameters) & $D$ fitted (4 parameters) \\
\hline
3  & 8.57 & 8.19          \\
6  & 6.76 & \textbf{6.30} \\
10 & 6.04 & 5.68          \\
\end{tabular}
\end{ruledtabular}
\end{table}

Using the same integration procedure as in Sec.~\ref{sec:sm-likelihood}, the limits in \Table{tab:stability} span 5.68--8.57 events, corresponding to shifts of $-2.6\%$ to $+8.0\%$ in the lower coupling boundary at fixed signal normalization.

Additional variations of the nominal model give limits of 5.82 and 6.84 events for FWHM values of 1.5 and 2.5~keV, respectively. Varying the parent photopeak half-width from 5~keV to 4 or 6~keV changes the limit by less than 0.001 events. These tests quantify the sensitivity of the limit to the fit configuration; they do not establish a double-escape signal.

To test the sensitivity to the energy scale near the signal, we shift
the centroids of both templates by $\pm0.3$~keV, keeping the selected
channels fixed. The resulting limits span 6.25--6.40 events, and the
best-fit signal remains zero.

\section{Rate normalization and coupling interpretation}
\label{sec:sm-rate}
Each formula unit of NaCl or NaI contains one sodium nucleus. Their molar masses, 58.44 and 149.89~g/mol, therefore give a NaI-equivalent target mass $M_{\rm eq}=2(149.89/58.44)~{\rm kg}=5.13~{\rm kg}$. The limit of 6.30 detected events in 55.53323~live days corresponds to 0.113 events per day. Using a year of 365.25 days, the efficiency-weighted exposure is $\epsilon_\gamma M_{\rm eq}t=0.018718~{\rm kg\,yr}$, yielding an upper limit of 337 radiative captures per NaI-equivalent kg per year.
Varying $\epsilon_\gamma$ between $0.022$ and $0.026$ changes the
90\% upper limit on the capture rate from $3.67\times10^2$ to
$3.11\times10^2~({\rm kg\,yr})^{-1}$ and shifts the lower coupling
boundary by about $2\%$. The efficiency affects the conversion from
detected events to a capture rate, not the signal-count posterior.
The quoted rate and coupling limits use the nominal efficiency.

The corresponding prediction per unit NaI-equivalent mass is
\begin{equation}
 R_{440}^{\rm pred}(\geff)=\frac{N_{\rm A}}{\mathcal M_{\rm NaI}}\,
    \Phi_a(\geff)\langle\sigma_{\rm abs}(\geff)\rangle B_\gamma ,
 \label{eq:rate_factors}
\end{equation}
where $N_{\rm A}$ is the Avogadro constant, and $\mathcal M_{\rm NaI}$ is the molar mass of NaI. The line flux $\Phi_a$ is integrated over axion energy, while $\langle\sigma_{\rm abs}\rangle$ is averaged over the incident line profile and includes its overlap with the sodium resonance. The radiative branching fraction is set to $B_\gamma=1$, consistently with the reference yield; the photopeak efficiency $\epsilon_\gamma$ is conditional on photon emission. For light axions at $|\geff|=10^{-7}$, the transparent-star median flux is $2.14\times10^5~{\rm cm^{-2}s^{-1}}$~\cite{Haxton:2025xqz,Haxton:2026pty}. Together with the line-averaged cross section $5.3\times10^{-41}~{\rm cm^2}$ at a source temperature of $10^9$~K~\cite{Haxton:2026pty}, this gives $R_{440}^{\rm pred}\simeq1.44\times10^{-3}~({\rm kg\,yr})^{-1}$.

The coupling interpretation is based on the predicted yield $N_{500}(\geff)$ for 500~kg~yr of active NaI~\cite{Haxton:2026ura,Haxton:2026pty}, shown as the solid curve in the lower panel of Fig.~2 of Ref.~\cite{Haxton:2026pty}. This prediction includes resonant sodium absorption and the benchmark Compton and Primakoff opacities. At fixed incident flux and capture cross section, the radiative-capture yield scales with the number of sodium nuclei and the live time. The SALE yield follows by rescaling the reference exposure by $M_{\rm eq}t/(500~{\rm kg\,yr})$ and applying the photopeak efficiency $\epsilon_\gamma$:
\begin{equation}
 S(\geff)=N_{500}(\geff)\,\frac{\epsilon_\gamma M_{\rm eq}t}{500~{\rm kg\,yr}} .
 \label{eq:rescale}
\end{equation}
The exclusion boundaries are obtained by intersecting the reference yield with $N_{500}=1.68\times10^5$, using logarithmic interpolation between adjacent points of the published curve. The intersections occur at $|\geff|\simeq2.20\times10^{-6}$ and $1.27\times10^{-2}$. The projected 3660-count threshold of the reference NaI study instead gives $8.4\times10^{-7}$ and approximately $1.5\times10^{-2}$. That projection uses the $3\sqrt{N_{\rm bg}}$ criterion, whereas the SALE exclusion is derived from the observed signal-count posterior. The quoted coupling interval is conditional on the adopted stellar flux and opacity model, whose uncertainties are not marginalized.

The dependence of the lower exclusion boundary on Galactic population fluctuations is evaluated using the 10th percentile of the flux distribution in Ref.~\cite{Haxton:2026pty}, $\Phi_{10}\simeq0.71\,\Phi_{\rm med}$. On the transparent branch, $R_{440}^{\rm pred}\propto |\geff|^4$ at fixed flux normalization. For a fixed line profile and detector response, the lower boundary shifts by a factor $(\Phi_{\rm med}/\Phi_{10})^{1/4}\simeq1.09$, from $2.20\times10^{-6}$ to $2.39\times10^{-6}$. This variation quantifies population scatter within the adopted Galactic model, without marginalizing over stellar evolution, nuclear response, or opacity. The same rescaling does not apply to the upper boundary, where stellar reabsorption changes the coupling dependence.

For QCD axions, the mass and nucleon couplings are related to the decay constant $f_a$ by~\cite{DiLuzio:2020wdo}
\begin{align}
 m_a&=5.70~\mu{\rm eV}\left(\frac{10^{12}~{\rm GeV}}{f_a}\right),\nonumber\\
 g_{app}&=C_p\frac{m_p}{f_a},\qquad
 g_{ann}=C_n\frac{m_n}{f_a}.
 \label{eq:mass_coupling}
\end{align}
For the benchmark KSVZ coefficients $C_p=-0.47$ and $C_n=-0.02$, the lower coupling boundary corresponds to $m_a\simeq28~{\rm eV}$, where the light-axion approximation remains accurate. This correspondence is specific to the chosen axion model. Applying the same conversion to the upper coupling boundary would give a mass of order 0.16~MeV, for which finite-mass corrections to the predicted rate are required. The light-axion calculation therefore determines a lower mass benchmark rather than a complete KSVZ mass-exclusion interval.

\section{Terrestrial and atmospheric propagation}
\label{sec:sm-propagation}
Terrestrial absorption introduces an additional propagation effect. Using the cross section averaged over a thermally broadened incident line at $10^9$~K~\cite{Haxton:2026pty}, the thin-target estimate of the optical depth for a sodium column $N_{\rm Na}$ is
\begin{equation}
 \tau_\oplus\simeq 5.3\times10^{-11}
 \left(\frac{N_{\rm Na}}{10^{30}~{\rm cm}^{-2}}\right)
 \left(\frac{|\geff|}{10^{-7}}\right)^2 .
 \label{eq:earth}
\end{equation}
For the reference column in \eq{eq:earth}, characteristic of a long path through the Earth, the estimated optical depth is approximately $3\times10^{-8}$ at the lower exclusion boundary and of order unity at the upper boundary. At appreciable optical depth, the transmitted spectrum must be calculated before averaging over the line profile. The average transmission at Gran Sasso additionally depends on the Galactic angular flux distribution, the terrestrial sodium profile, and the live-time distribution in sidereal phase.

Resonant absorption on atmospheric sodium is negligible. For a representative mesospheric sodium column $N_{\rm Na}^{\rm atm}=10^{10}~{\rm cm}^{-2}$, the same line-averaged cross section gives $\tau_{\rm atm}\simeq9\times10^{-21}$ even at the upper SALE crossing, $|\geff|\simeq1.27\times10^{-2}$.

For a detected line at sufficiently strong coupling, terrestrial absorption could also supply directional information through its time dependence. Axions arriving from below the horizon traverse a much larger terrestrial column than those arriving from above. As the Earth rotates relative to an anisotropic Galactic flux, this contrast can produce a modulation with a sidereal period, approximately 23~h~56~min, even in a detector that does not reconstruct the incident direction. The amplitude and phase depend on the source distribution, the coupling, and the detector latitude; an isotropic flux would not produce this rotation-induced modulation. A time-resolved analysis would require the signal statistics, live-time history, and instrumental stability to be assessed independently.

The reported interval includes neither a terrestrial-attenuation correction nor a sidereal-modulation analysis.

\section{Coupling-space comparison}
\label{sec:sm-coupling}
The comparison in \fig{fig:parameter_space} fixes $r=C_n/C_p$ for each nucleon-coupling benchmark and neglects the proton--neutron mass difference, using a common nucleon mass of 0.939~GeV. The KSVZ coefficients are specified in Sec.~\ref{sec:sm-rate}. For DFSZ, the mixing-angle convention of Ref.~\cite{Haxton:2026pty} gives
\begin{align}
 C_p&=-0.182-0.435\sin^2\beta,\nonumber\\
 C_n&=-0.160+0.414\sin^2\beta .
 \label{eq:dfsz_coefficients}
\end{align}
The endpoint ratios are $r=0.879$ and $-0.412$. The model-aligned coupling $g_\parallel=g_{app}+r g_{ann}$ used in Fig.~10 of Ref.~\cite{Haxton:2026pty} is related to the sodium coupling by
\begin{equation}
 |g_{\rm Na}|=\frac{|1-0.062r|}{1+r^2}|g_\parallel|.
 \label{eq:rotated_basis}
\end{equation}
This transformation expresses the constraints in the sodium-coupling basis without changing the excluded parameter values.

The SN1987A cooling bound requires that axion emission not shorten the observed neutrino burst excessively~\cite{Raffelt:1987yt}. Nucleon bremsstrahlung, $NN\to NNa$, produces the relevant flux; corrections beyond the one-pion-exchange approximation are calculated in Ref.~\cite{Carenza:2019pxu}. The blue band in \fig{fig:parameter_space} follows the ellipsoidal parametrization and trapping ceiling adopted in Ref.~\cite{Haxton:2026pty}, based on Ref.~\cite{Caputo:2024oqc}:
\begin{align}
 1.19\times10^{-9}&<B_{\rm SN}\lesssim3\times10^{-7},\nonumber\\
 B_{\rm SN}&=\left[(g_{app}+0.435g_{ann})^2
                  +1.45g_{ann}^2\right]^{1/2}.
 \label{eq:sn_comparison}
\end{align}
The upper endpoint represents suppression of the escaping axion luminosity by trapping. At fixed $r$, define
\begin{align*}
 d_r&=|1-0.062r|,\\
 b_r&=\left[(1+0.435r)^2+1.45r^2\right]^{1/2}.
\end{align*}
Then $|g_{\rm Na}|=d_r|g_{app}|$ and $B_{\rm SN}=b_r|g_{app}|$, so the plotted interval is
\begin{equation}
 \frac{d_r}{b_r}1.19\times10^{-9}
 <|g_{\rm Na}|\lesssim
 \frac{d_r}{b_r}3\times10^{-7}.
 \label{eq:sn_sodium}
\end{equation}
For SNO, solar $p+d\to{}^3{\rm He}+a$ produces 5.5-MeV axions~\cite{Raffelt:1982dr}, which can dissociate deuterons in the detector, $a+d\to p+n$. The neutron-yield constraint was derived in Ref.~~\cite{Bhusal:2020bvx}. Production and detection select the isovector coupling $(g_{app}-g_{ann})/2$, giving a fourth-power dependence of the event rate when solar attenuation is negligible. The upper boundary of the escaping-flux region follows the reinterpretation in Ref.~\cite{Haxton:2026pty}, in which absorption on the odd-neutron nuclei $^{13}$C and $^{17}$O limits the outgoing flux through the neutron coupling. The resulting exclusion conditions are
\begin{equation}
 \left|\frac{g_{app}-g_{ann}}{2}\right|>1.9\times10^{-5},
 \qquad |g_{ann}|<0.95\times10^{-3}.
 \label{eq:sno_comparison}
\end{equation}
For the chosen benchmark ratios, they become
\begin{align}
 |g_{\rm Na}|&>\frac{2d_r}{|1-r|}1.9\times10^{-5},\nonumber\\
 |g_{\rm Na}|&<\frac{d_r}{|r|}0.95\times10^{-3}.
 \label{eq:sno_sodium}
\end{align}
Both comparison bands are effectively mass independent over the plotted range, where the relevant axion energies greatly exceed $m_a$. The dashed NaI boundaries, $8.4\times10^{-7}$ and $1.5\times10^{-2}$, are obtained from the projected counting criterion of Refs.~\cite{Haxton:2026ura,Haxton:2026pty}, whereas the SALE exclusion is derived from the observed count posterior. The comparison curves implement these literature prescriptions without refitting the underlying data.

For the KSVZ nucleon benchmark, the upper boundary of the reference SN1987A cooling band is $|\geff|\simeq2.9\times10^{-7}$, while the SNO exclusion begins at $|\geff|\simeq4.0\times10^{-5}$, approximately 18 times the lower SALE boundary. The extent of additional coverage relative to these bands depends on other astrophysical and model-dependent constraints. A supernova calculation including pion processes finds a cooling exclusion extending to $|g_{app}|\simeq2.5\times10^{-6}$ for $g_{ann}=0$~\cite{Lella:2023bfb}, close to the lower SALE boundary in that limit. The Kamiokande-II photon constraint further depends on axion propagation through the outer supernova layers~\cite{Lella:2023bfb,Haxton:2026pty}. Isolated neutron-star cooling constrains QCD axions~\cite{Buschmann:2021juv}, with applicability at strong coupling determined by axion escape from the star.

\section{Implications for QCD axion models}
\label{sec:sm-models}
At the DFSZ intersections with the lower SALE boundary (21 and 77~eV), the photon couplings of the canonical DFSZ models exceed the globular-cluster cooling bound~\cite{Ayala:2014pea}. The DFSZ curves in \fig{fig:parameter_space} thus illustrate the reach in nucleon couplings, not the viability of the full models. In KSVZ-type models, the axion--photon coupling is proportional to $E/N-1.92(4)$, where $E$ and $N$ are the electromagnetic and color anomalies of the Peccei--Quinn current, respectively, and the second term is the model-independent QCD contribution~\cite{GrillidiCortona:2015jxo}. With several heavy quarks, the contributions to $E$ and $N$ are summed separately, with weights fixed by the quarks' gauge representations and Peccei--Quinn charges. For example, one choice of two heavy-quark representations gives $E/N=23/12\simeq1.917$, nearly canceling the QCD contribution without requiring a corresponding suppression of the nucleon couplings (see Refs.~\cite{Kaplan:1985dv,DiLuzio:2016sbl,DiLuzio:2017pfr,Plakkot:2021xyx,DiLuzio:2024xnt}
for examples and classifications of photophobic hadronic axion models).

The cancellation in the photon coupling does not in general suppress the electron coupling. Although absent at tree level in KSVZ-type models, the latter is generated by electroweak and gluon-induced radiative corrections~\cite{Bauer:2017ris,Choi:2021kuy}. For the $E/N=23/12$ example, taking the heavy-quark masses near $f_a$, the leading-log gauge contribution alone gives $|g_{ae}|\sim10^{-12}$ at $m_a\simeq28~{\rm eV}$ (Eq.~(26) of Ref.~\cite{Bauer:2017ris}), above the red-giant cooling limit of $1.5\times10^{-13}$~\cite{Levasseur:2026hjn}. This example illustrates photon suppression; viability at the SALE intersection would require additional suppression of the electron coupling.

A sufficiently low reheating temperature can suppress the thermal axion abundance and relax cosmological mass bounds~\cite{Carenza:2021ebx,Arias:2023wyg}. For hadronic QCD axion models with sufficiently suppressed photon and electron couplings and a small thermal relic abundance, SALE tests parameter space beyond the reference SN1987A and SNO exclusions in \fig{fig:parameter_space}.
\raggedbottom
\end{document}